\documentclass[journal=jctcce,manuscript=journal]{achemso}
\usepackage{amsmath}
\usepackage{amssymb}
\usepackage{amsfonts}
\usepackage{multirow}
\usepackage{booktabs}
\usepackage{bm}
\usepackage{dcolumn}
\usepackage[T1]{fontenc}
\usepackage[version=3]{mhchem}
\usepackage{subcaption}
\usepackage{caption}
\usepackage{graphicx}
\usepackage{xcolor}
\usepackage{accents}
\usepackage[colorlinks,linkcolor=blue,urlcolor=blue,filecolor=blue,citecolor=blue]{hyperref}
\usepackage{longtable}
\usepackage{threeparttablex}
\usepackage{siunitx}
\setkeys{acs}{articletitle = true}

\allowdisplaybreaks[1]
\graphicspath{{figure/}}
\makeatother

\author{Yu Zhang}
\affiliation{School of Chemistry and Biological Engineering,
University of Science and Technology Beijing, Beijing 100083, China}
\author{Junzi Liu}
\email{jliu413@ustb.edu.cn}
\affiliation{School of Chemistry and Biological Engineering,
University of Science and Technology Beijing, Beijing 100083, China}

\title{Unitary Coupled-Cluster (UCC) Approaches for Core Ionization:
Core-Valence-Separated UCC-Based Electron Propagator Theory and $\Delta$UCC
Methods}

\begin{document}

\begin{tocentry}
  \centering
  \includegraphics[width=0.7\textwidth]{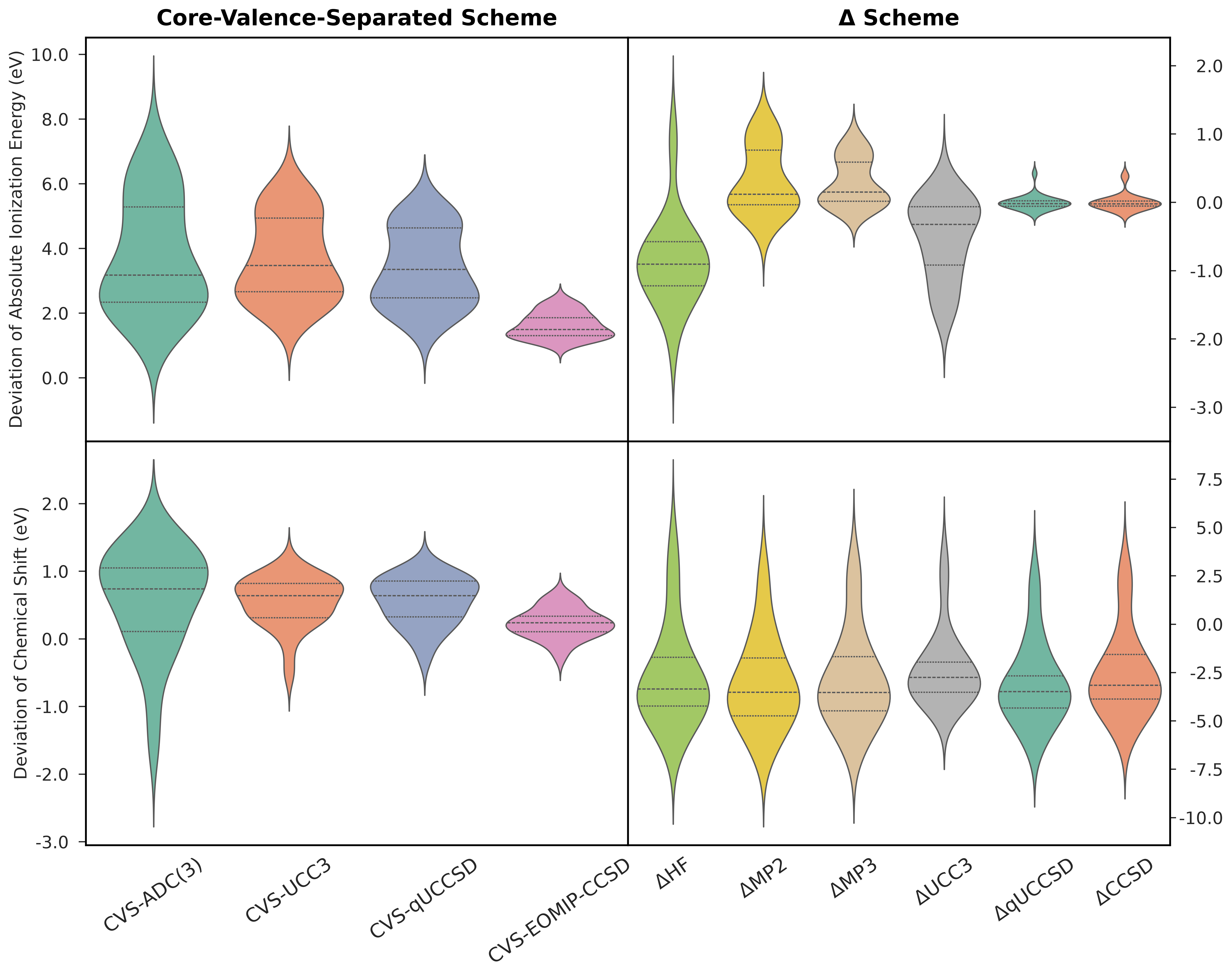}
\end{tocentry}

\begin{abstract}
We extend the recently developed unitary coupled-cluster (UCC)-based electron
propagator theory (EPT) framework (\emph{J. Chem. Theory Comput.} \textbf{2026},
22, 3341--3357) to core-ionized states by implementing the core-valence
separation (CVS) scheme, leading to the CVS-IP-UCC3 and CVS-IP-qUCCSD methods
for calculating core ionization energies (IEs) and chemical shifts.
Their performance is systematically benchmarked with established CVS-based
response methods, including CVS-ADC(3) and CVS-EOMIP-CCSD, and compared with that
of the corresponding state-specific $\Delta$UCC3 and $\Delta$qUCCSD approaches.
Among the Hermitian CVS-based response methods examined, CVS-IP-qUCCSD achieves the
highest accuracy for absolute core IEs, with a mean absolute deviation
(MAD) of 3.38 eV and a standard deviation (SD) of 1.15 eV, approximately two
and three times the corresponding values for CVS-EOMIP-CCSD, respectively.
These sizable errors primarily reflect the limitations of the ``1h+2h1p''
ionization manifold in capturing core-hole-induced orbital relaxation.
State-specific orbital optimization in the $\Delta$ approaches substantially
improves the accuracy of absolute core IEs, with $\Delta$qUCCSD achieving an
MAD of 0.07 eV and an SD of 0.11 eV, comparable to those of $\Delta$CCSD. The
superior performance of qUCCSD over UCC3 in both formulations underscores the
importance of an appropriate UCC truncation scheme, while emphasizing the need
for improved descriptions of orbital relaxation and greater numerical robustness.
\end{abstract}

\section{Introduction}
From static electronic-structure characterization to ultrafast dynamical studies
\cite{Stohr1997,Van_Bokhoven2016,deGroot2001,Fadley2010,Greczynski2020,Stolow2004,
Young2018,Kraus2018,Romain2019,Carlson2026},
the capabilities of X-ray spectroscopy have advanced considerably with
continuing developments in light sources, including synchrotrons
\cite{Zholents1996,Schoenlein2000,Rousse2004,Bilderback2005,Herman2012,Mobilio2015},
X-ray free electron lasers (XFEL)
\cite{Feldhaus2005,Young2010,McNeil2010,Rohringer2012,Ishikawa2012,Pellegrini2016,
Seddon2017,Rudenko2017,Huang2021},
and high-harmonic-generation (HHG) sources\cite{McPherson1987,Ferray1988,Spielmann1997,
Winterfeldt2008,Cousin2014,Fan2015,Boutu2015,Calegari2016,Pertot2017,Johnson2019}.
In particular, time-resolved X-ray absorption spectroscopy
(TRXAS)\cite{Koningsberger1988,Natoli2003,Bressler2004,Rehr2005,Chen2014,Milne2014}
has emerged as a powerful tool for resolving the electronic structure of
core-level states and tracking the temporal evolution of transient species and
electronic states, owing to its element specificity and sensitivity to the
local chemical environment\cite{Chergui2017,Bhattacherjee2018}.
These experimental developments impose increasingly stringent demands on
theoretical and computational chemistry.
\cite{Rehr2000,Norman2018,Besley2020,Kasper2020,Rankine2021}
Accurate interpretation and simulation of time-resolved X-ray spectra require
not only reliable predictions of the energies and spectroscopic properties of
core-ionized or core-excited states but also an accurate description of these
states in dynamically relevant regions of the potential energy surfaces (PESs).
Recent experimental and theoretical studies of ultrafast dynamics have revealed
complex relaxation pathways of core-ionized or core-excited states mediated by
conical intersections (CIs) during nonadiabatic processes.
\cite{Wolf2017,Wolf2019,Northey2020,Scutelnic2021,
Kristina2021,Neville2016,Hua2019,Segatta2020,Kaczun2023,Kjønstad2024}
Therefore, robust quantum chemical methods capable of accurately describing
core-ionized or core-excited states across dynamically relevant regions of
their PESs are essential for investigating the associated dynamical processes.

Core-ionized or core-excited states can, in principle, be described using a
broad range of established excited-state quantum-chemical methods.
Compared with valence-ionized or valence-excited states, however, their
accurate treatment requires both avoiding spurious coupling to high-lying
valence and continuum states and adequately describing the pronounced orbital
relaxation induced by core-hole creation.
\cite{Rehr2000,Norman2018,Besley2020,Kasper2020,Jahnke2020,Rankine2021}
Consequently, numerous response-theory-based approaches have been developed
or adapted to treat core-level states.
\cite{Cederbaum1980,Barth1985,Trofimov2000,Schirmer2001,Wenzel2014,Wenzel2015,
Wenzel2016,Fransson2019,Majee2026,Mester202604,de_Moura2022,Mazin2023,Ahmed2025,
Ekstrom2006PRL,Kauczor2014,Setten2018,Peng2018,Golze2020,Tan2021,Vila2021,
Zhu2021,Yao2022,Li2022,Kehry2023,Kocklauner2025,
Asmuruf2008,Maganas2014,Ehlert2017,Oosterbaan2018,Hanson2019,
Stener2003,Nakata2007,DeBeer2008,Tsuchimochi2008,Besley2010,Liang2011,Lopata2012,
Ljubic2016,Vinson2011,Hillenbrand2025,Peng2019,
Nooijen1995IPEOMMBPT2,Nooijen1995,Kuramoto2004,Ohtsuka2006,Ehara2009,Besley2012,
Coriani2012_PRA,Coriani2012_JCTC,Coriani2015,Southworth2015,Peng2015,Nascimento2017,
Vidal2019,Liu2019,Vidal2020PCCP,Rehr2020,Vidal2020JPCL,Faber2020,Carbone2019,Matthews2020,
Halbert2021,Skeidsvoll2022,Andersen2022,Pant2022,Schnack2023,Manna2024,Lin2024,Wu2025,
Ranga2021,Simons2022,Casanova2025,
Datta2009,AKDutta2014,Maganas2019,Song2024}
Various specialized approximations, methods, and algorithms --
including the complex polarization propagator (CPP) method,\cite{Ekstrom2006PRL,Kauczor2014}
the reduced single-excitation space approximation,\cite{Asmuruf2008,Besley2010,Ljubic2016}
Sakurai-Sugiura projection method,\cite{Tsuchimochi2008}
the asymmetric Lanczos-chain algorithm,\cite{Coriani2012_PRA,Coriani2012_JCTC}
the Arnoldi algorithm\cite{Southworth2015},
the energy-specific strategy\cite{Liang2011,Lopata2012,Peng2015,Hillenbrand2025},
and particularly the core-valence separation (CVS) scheme
\cite{Cederbaum1980,Barth1985,Trofimov2000,Schirmer2001,Stener2003,Coriani2015} --
have been employed to efficiently access high-energy core-level states while
addressing numerical instabilities associated with their coupling to valence and
continuum states. Among these methods, the equation-of-motion coupled-cluster (EOM-CC)
framework combined with the CVS scheme has become one of the most successful
and widely used approaches for core-ionized or core-excited states, benefiting
from the systematically improvable hierarchy of CC models and the
favorable size-extensivity and size-intensivity of CC/EOM-CC methods.
\cite{Coriani2012_PRA,Coriani2012_JCTC,Coriani2015,Peng2015,Southworth2015,
Nascimento2017,Vidal2019,Liu2019,Vidal2020PCCP,Rehr2020,Vidal2020JPCL,Faber2020,
Carbone2019,Matthews2020,Halbert2021,Skeidsvoll2022,Andersen2022,Pant2022,
Schnack2023,Manna2024,Lin2024,Wu2025,Ranga2021,Simons2022,Casanova2025,
Ambroise2021,Delgado2025}
Extensive studies have demonstrated that CVS-EOM-CC approaches can achieve
high accuracy for core-ionization or core-excitation energies, with maximum
absolute deviation (MaxAD) lower than 0.3 eV in favorable cases.\cite{Liu2019,Carbone2019}
Nevertheless, CVS-EOM-CC and other response-theory-based methods generally rely
on higher-level correlation treatments or more elaborate formulations to
sufficiently recover the orbital relaxation associated with core-hole creation.
\cite{Matthews2020,Simons2022}
For example, the mean absolute deviation (MAD) of CVS-EOMIP-CCSD has been
reported to be approximately an order of magnitude greater than that of
CVS-EOMIP-CCSDT\cite{Liu2019}.
In this respect, $\Delta$ methods are particularly well suited to core-level
states because they construct and optimize the target states directly in
a state-specific manner. A wide variety of wave-function and density-functional
methods have been formulated within the $\Delta$ strategy
\cite{Bagus1965,Deutsch1976,Schmitt1992,Agren1994,Chong1995CPL,Triguero1998,
Triguero1999,Ekstrom2006PRA,Besley2009,Ljubic2016,Kahk2019,Hait2020,
Cunha2022,Hait2024,Derricotte2015,Verma2016,Pueyo2016,Levi2020,Janesko2023,
Zhu2026,Xu2022,Liu2024,Gollmann2025,
Grofe2021,Shim2011,Ljubic2014,Su2016,South2016,Smiga2018,Zamani2023,
Zamani2024,Morgunov2024,
Lee2019,Zheng2019,Zheng2020,Zheng2022,Arias2022,
Jensen1987,Naves1991,Agren1993,Duflot2010,Brabec2012,Sen2013,Sen2018,
Rocha2011,Josefsson2012,Pinjari2014,Bagus2016,Guo2016,Delcey2019,Coutinho2021,
Jenkins2022,Sousa2024,Fouda2025,
Huang2022,Huang2024,Huang2025,Ge2026}.
By explicitly accounting for orbital relaxation through separate
optimizations of the ground and core-ionized/core-excited states,
$\Delta$ methods often provide core-ionization/core-excitation energies closer
to experimental values than response-theory-based approaches of a similar
theoretical level. Within the coupled-cluster framework, $\Delta$CC methods have
generally shown reliable accuracy for core-ionization energies, with
$\Delta$CCSD(T) yielding results comparable to those of CVS-EOMIP-CCSDT.
\cite{Zheng2019,Zheng2022}
Despite the good performance of both $\Delta$CC and CVS-EOM-CC methods for
core-level states, their non-Hermitian structure may limit their applicability
in studies involving certain regions of potential energy surfaces, particularly
CIs relevant to nonadiabatic processes.
\cite{Hattig2005,Kohn2007,Kjonstad2017,Thomas2021}
Moreover, recent work has shown that EOM-CC does not strictly preserve size
intensivity for the two-electron transition density associated with excitonic
couplings.\cite{Kohn2026} These considerations motivate the development of a
Hermitian, EOM-CC-like framework as a valuable complementary approach for the
theoretical treatment of core-ionized and core-excited states.

Recently developed unitary coupled-cluster (UCC)-based self-consistent electron
propagator theory (EPT) is a Hermitian EOM-CC-like framework for describing
electron-detached and electron-attached states.\cite{Zhang2026}
By retaining desirable features of conventional CC/EOM-CC methods while
avoiding the non-Hermitian structure of the EOM-CC eigenvalue equation,
UCC-EPT offers a promising framework for extension to core-ionized states.
Two practical UCC-EPT methods for ionized states, IP-UCC3 and IP-qUCCSD,
have been implemented and systematically evaluated.\cite{Zhang2026}
Benchmark calculations show that IP-qUCCSD achieves an overall accuracy comparable
to that of EOMIP-CCSD and outperforms the closely related Hermitian
third-order and fourth-order algebraic diagrammatic construction (IP-ADC(3) and
IP-ADC(4)) methods.\cite{Zhang2026} These results reflect the potential
of UCC-EPT as a distinctive alternative to conventional EOM-CC approaches for
ionized states, with particular promise for states in the vicinity of conical
intersections (CIs). However, UCC-EPT has not yet been extended to core-ionized
states. Such an extension would provide a new Hermitian EOM-CC-like methods
for core-level states, while its mathematical structure may be particularly
valuable for future studies of PESs and associated nonadiabatic dynamics.
Furthermore, given the established applications of CVS-ADC methods to
core-level states\cite{Trofimov2000,Schirmer2001,Wenzel2014,Wenzel2015,Wenzel2016,
Fransson2019,Majee2026,Mester202604,de_Moura2022,Mazin2023,Ahmed2025}
and previous comparisons between UCC-based propagator theories and ADC approaches,
\cite{Liu2022,Yu2025,Zhang2026} a corresponding UCC-EPT formulation for core-level
state would enable a systematic assessment of these two Hermitian frameworks in
terms of their accuracy, robustness, and applicability.

In this work, we extend the UCC-EPT framework to core-ionized states through
an efficient implementation of the CVS scheme, yielding two practical methods,
CVS-IP-UCC3 and CVS-IP-qUCCSD. We also perform $\Delta$UCC3 and $\Delta$qUCCSD
calculations for core-ionization energies, enabling direct comparisons between
the CVS-UCC-EPT and $\Delta$UCC strategies at corresponding levels of UCC
approximation. Their performance is systematically assessed through benchmark
calculations: the CVS-UCC-EPT methods are compared with CVS-ADC(3) and
CVS-EOMIP-CCSD, whereas the $\Delta$UCC methods are compared with $\Delta$MP2,
$\Delta$MP3, and $\Delta$CCSD. This paper is organized as follows:
\hyperref[Sec2]{Section 2} reviews the theoretical background of UCC and
UCC-EPT and presents the CVS-UCC-EPT and $\Delta$UCC formulations.
\hyperref[Sec3]{Section 3} examines the computational efficiency of the CVS-UCC-EPT
implementations and provides the computational details.
\hyperref[Sec4]{Section 4} presents the benchmark results and discusses the
performance of the different methods. Finally, \hyperref[Sec5]{Section 5}
summarizes the main findings and discusses future directions.

\section{Theory}
\label{Sec2}
\subsection{Unitary Coupled-Cluster-Based Electron Propagator Theory for Core-Ionized States} 
The UCC-based EPT for core-ionized states is developed within the general
UCC-EPT framework, which has been described in detail in ref~\citenum{Zhang2026}.
Here, we briefly review the underlying theoretical formulation.
The UCC ground-state wave function is constructed by applying the unitary wave
operator $e^{\hat{\sigma}}$ to a reference state $|\Phi_0\rangle$, typically
chosen as the Hartree-Fock determinant
\begin{equation}
|\Psi_{\mathrm{gr}} \rangle = e^{\hat{\sigma}} |\Phi_0 \rangle.
\end{equation}
Here, the anti-Hermitian cluster operator $\hat{\sigma}$ is defined as
$\hat{\sigma}=\hat{T}-\hat{T}^{\dagger}$, where $\hat{T}$ and $\hat{T}^{\dagger}$
are the excitation and de-excitation operator, respectively. 
The anti-Hermiticity of $\hat{\sigma}$ ensures that $e^{\hat{\sigma}}$ is
unitary and, consequently, that the similarity-transformed Hamiltonian
$\bar{H}=e^{-\hat{\sigma}}\hat{H}e^{\hat{\sigma}}$ is Hermitian. 
In the UCC model with single and doubles excitations (UCCSD),
the excitation and de-excitation operators are given by
\begin{align}
  \hat{T}&=\sum_{ai} t^{a}_{i}\{\hat{a}^{\dagger}_{a}\hat{a}_{i} \} + 
  \frac{1}{4}\sum_{abij} t_{ij}^{ab}\{\hat{a}^{\dagger}_{a}\hat{a}^{\dagger}_{b}\hat{a}_{j}\hat{a}_{i} \},\
  \label{amp}\\
  \hat{T}^{\dagger}&=\sum_{ai}(t^{a}_{i})^{*}\{\hat{a}^{\dagger}_{i}\hat{a}_{a} \}+
  \frac{1}{4}\sum_{abij}(t_{ij}^{ab})^{*}\{\hat{a}^{\dagger}_{i}\hat{a}^{\dagger}_{j}\hat{a}_{b}\hat{a}_{a}\},
  \label{amp_dag}
\end{align}
where $t_i^a$ and $t_{ij}^{ab}$ denote the single- and double-excitation
cluster amplitudes, respectively. The indices $\{i,j,k,\dots\}$ label occupied orbitals,
whereas $\{a,b,c,\dots\}$ label virtual orbitals. The UCC cluster amplitudes are
determined by solving the corresponding projected amplitude equations
\begin{equation}
0=\langle \Phi_l|\bar{H}|\Phi_0\rangle,
\end{equation}
where $\{\Phi_l\}$ denotes the set of excited determinants included in the
chosen model. For UCCSD, this set comprises the singly excited
determinant $\{\Phi_i^a\}$ and the doubly excited determinants
$\{\Phi_{ij}^{ab}\}$. Once the cluster amplitudes have been obtained, the UCC
correlation energy is evaluated as
\begin{equation}
  E_{\mathrm{corr}}^{\mathrm{UCC}}= \langle \Phi_0|\bar{H}|\Phi_0\rangle.
\end{equation}

By introducing self-consistent operator manifolds\cite{Prasad1985}
into electron propagator theory (EPT) based on the UCC wave function, UCC-based
EPT methods have been developed for electron-detached (ionized) and
electron-attached states.\cite{Zhang2026} In UCC-EPT, ionization energies
are obtained from the poles of the electron-detachment component of the
electron propagator. Equivalently, the energies and wave functions of ionized
state can be determined by solving the corresponding eigenvalue equation
\begin{equation}
  \bar{H}\hat{R}|\Phi_0\rangle = E^{\mathrm{IP}}\hat{R}|\Phi_0\rangle.
\label{eigen_eq}
\end{equation}
Here, the ionization operator $\hat{R}$ is expanded within a chosen operator manifold
$\{\hat{b}^\dagger_I\} = \{ \hat{a}_i \} \cup \{\hat{a}_a^\dagger \hat{a}_j \hat{a}_i\}$,
corresponding to the ``one-hole'' and ``two-hole-one-particle'' (1h + 2h1p)
configuration space. The ionization operator is thus expressed as
\begin{equation}
\hat{R} = \sum_i r_i \hat{a}_i + \frac{1}{2}\sum_{ija} r_{ij}^{a}
\hat{a}^\dagger_a \hat{a}_j \hat{a}_i.
\end{equation}
Accordingly, the wave function of the $L$-th ionized state is given by
\begin{equation}
|\Psi^{\mathrm{IP}}_{L}\rangle=\sum_{I}R_{IL}e^{\hat{\sigma}}\hat{b}^{\dagger}_{I}|\Phi_0\rangle.
\end{equation}
Although this eigenvalue equation has a structure similar to that of the
corresponding EOMIP-CCSD equation, the UCC-EPT eigenvalue matrix is Hermitian,
in contrast to the conventional EOM-CC counterpart.
In the space spanned by the 1h and 2h1p configurations associated with the chosen
operator manifold, the eigenvalue equation (eq~\ref{eigen_eq}) can be written in
block-matrix form as
\begin{equation}
  \begin{bmatrix}
    \bar{H}_{\mathrm{1h-1h}}   &\bar{H}_{\mathrm{1h-2h1p}}  \\
    \bar{H}_{\mathrm{2h1p-1h}} &\bar{H}_{\mathrm{2h1p-2h1p}}\\
  \end{bmatrix}
  \begin{bmatrix}
    R_{\mathrm{1h}}    \\
    R_{\mathrm{2h1p}}  \\
  \end{bmatrix} = E^{\mathrm{IP}}
  \begin{bmatrix}
    R_{\mathrm{1h}}    \\
    R_{\mathrm{2h1p}}  \\
  \end{bmatrix}.
  \label{IP_seq_eq}
\end{equation}
Each block of the eigenvalue matrix contains the matrix elements that couple
the corresponding configuration subspaces. Specifically, $\bar{H}_{\mathrm{1h-1h}}$
denotes the ``one-hole--one-hole'' block, which involves $\bar{H}_{ij}$.
The off-diagonal blocks $\bar{H}_{\mathrm{1h-2h1p}}$ and $\bar{H}_{\mathrm{2h1p-1h}}$
are the couplings between the 1h and 2h1p subspaces and contain $\bar{H}_{ij,ka}$
and $\bar{H}_{ka,ij}$, respectively. Finally, $\bar{H}_{\mathrm{2h1p-2h1p}}$ is
the ``two-hole-one-particle--two-hole-one-particle'' block, which includes
$\bar{H}_{ij}$, $\bar{H}_{ab}$, $\bar{H}_{ij,kl}$, and $\bar{H}_{ia, bj}$.
Unlike the similarity-transformed Hamiltonian $\bar{H}$ in conventional CC theory,
$\bar{H}$ in UCC theory retains Hermiticity but has a nonterminating commutator
expansion. Consequently, a balanced truncation scheme is essential for practical
UCC-EPT calculations. Two practical approaches, IP-UCC3 and IP-qUCCSD, have been
developed and implemented within the UCC-EPT framework for ionized states.\cite{Zhang2026}

Extending UCC-EPT to core-ionized states presents additional challenges because
these high-energy states are often energetically embedded in the dense manifold
of high-lying valence-ionized states and continuum states.
Consequently, conventional iterative eigensolvers, such as the Davidson
algorithm\cite{Davidson1975}, may encounter convergence difficulties in targeting
the desired core-ionized state. Moreover, even when the targeted states are
successfully obtained, spurious coupling to high-lying valence and continuum states
may compromise the accuracy of the calculated core-level spectra.\cite{Liu2019}
To address these difficulties, the core-valence separation (CVS) scheme
\cite{Cederbaum1980,Coriani2015} has been widely adopted in response-theory
calculations of core-level states.

\begin{figure}
  \centering
  \includegraphics[width=0.95\textwidth]{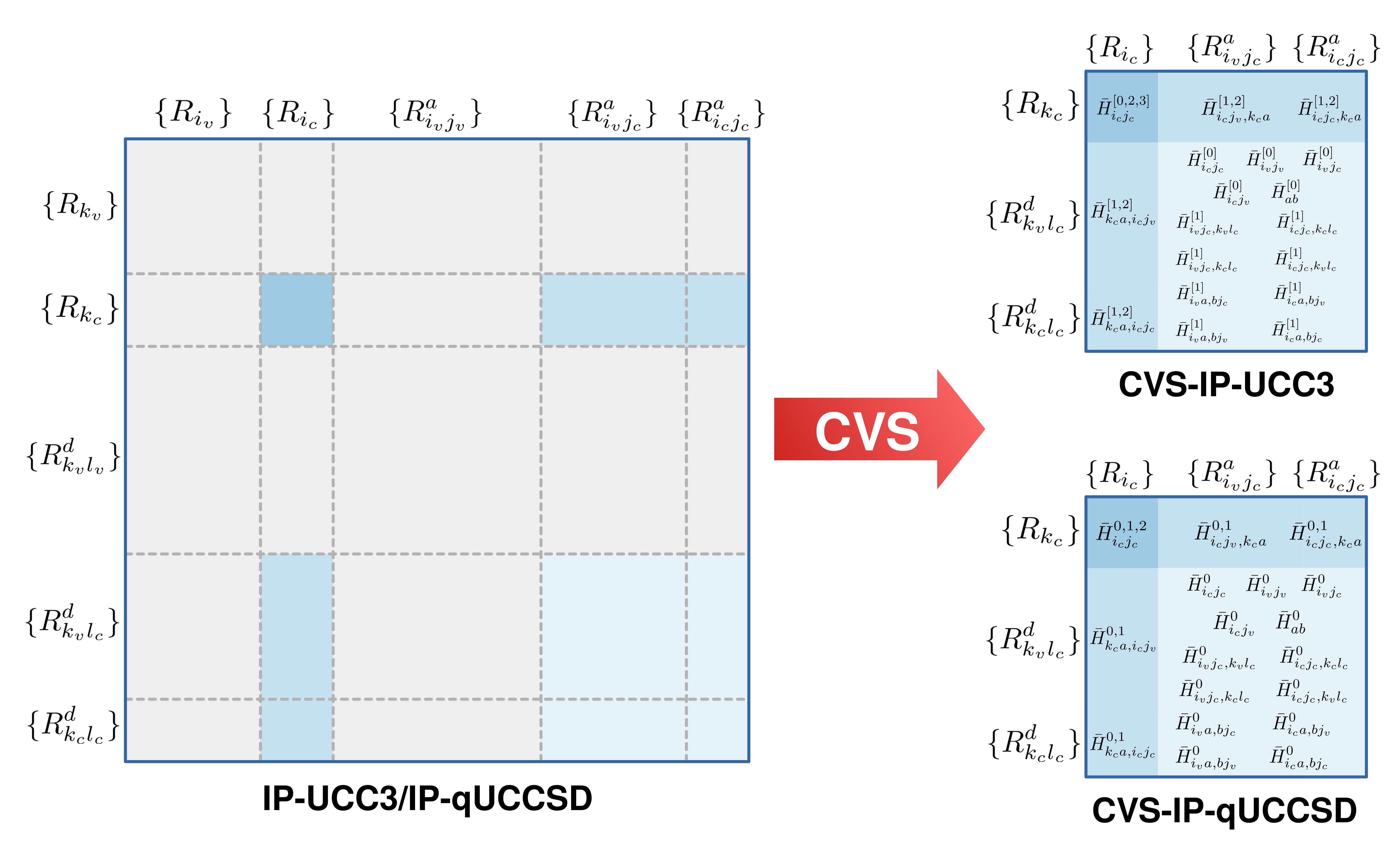}
  \caption{Schematic block structure of the IP-UCC3/IP-qUCCSD electron-detachment matrix and the corresponding
    matrices obtained using the CVS-scheme. The blue-shaded blocks indicate the retained matrix elements.
    Superscripts on the similarity-transformed Hamiltonian ($\bar{H}$) denote the retained perturbation order
    in CVS-IP-UCC3 and commutator orders in CVS-IP-qUCCSD, respectively.}
  \label{fig:cvs}
\end{figure}

The CVS scheme\cite{Coriani2015} neglects the coupling between the targeted 
core-ionized states and pure-valence ionized states by excluding configurations
without core holes from the operator manifold used in the UCC-EPT eigenvalue equations.
To implement this approximation, the occupied orbitals of the reference
determinant are partitioned into two subsets: ``core'' and ``valence'' orbitals.
The ``core'' subset, denoted by $\{i_c, j_c, k_c, \dots\}$, consists of the
occupied orbitals involved in the targeted core-ionization processes. The
remaining occupied orbitals form the ``valence'' subset, denoted by $\{i_v, j_v, k_v, \dots\}$.
Accordingly, the CVS ionization operator $\hat{R}^{\mathrm{CVS}}$ is expressed as
\begin{equation}
  \hat{R}^{\mathrm{CVS}} = \sum_{i_c} r_{i_c} \hat{a}_{i_c} +
  \sum_{i_v j_c a}r_{i_v j_c}^{a} \hat{a}_a^\dagger \hat{a}_{j_c} \hat{a}_{i_v} +
  \frac{1}{2}\sum_{i_c j_c a}r_{i_c j_c}^{a} \hat{a}_a^\dagger \hat{a}_{j_c} \hat{a}_{i_c}.
  \label{CVS_R_op}
\end{equation}
Thus, the CVS ionization operator excludes the amplitudes ${r_{i_v}}$ and $\{r_{i_v j_v}^{a}\}$
associated with pure-valence ionization configurations. As a result, the similarity-transformed
Hamiltonian matrix is projected onto the subspace spanned by configurations containing at least
one core hole. Its schematic block structure is illustrated in Figure~\ref{fig:cvs}.
The resulting CVS-projected eigenvalue problem can be solved using conventional
eigensolver to obtain the targeted core-ionized states. The corresponding residual vectors
$\tilde{r}_{i_c}$, $\tilde{r}_{i_c j_c}^{a}$, and $\tilde{r}_{i_v j_c}^{a}$ are expressed as
\begin{align}
\tilde{r}_{i_c}
  &= \langle \Phi_{i_c}|(\bar{H} - E^{\mathrm{IP}})\hat{R}^{\mathrm{CVS}}| \Phi_0\rangle \nonumber \\
  &=-E^{\mathrm{IP}}r_{i_c} - \sum_{j_c}\bar{H}_{j_c i_c} r_{j_c}
    -\frac{1}{2}\sum_{j_c k_c d} \bar{H}_{j_c k_c, i_c d}r_{k_c j_c}^{d}
    -\sum_{j_c k_v d} \bar{H}_{j_c k_v, i_c d}r_{k_v j_c}^{d}, \label{residual1}  \\
  \tilde{r}_{i_c j_c}^{a}
  &= \langle \Phi_{i_c j_c}^{a}|(\bar{H} - E^{\mathrm{IP}})\hat{R}^{\mathrm{CVS}}| \Phi_0\rangle \nonumber \\
  &=-E^{\mathrm{IP}}r_{i_c j_c}^{a}-\sum_{k_c} \bar{H}_{k_c a, j_c i_c}r_{k_c}
     -P(i_c j_c)\sum_{k_c} \bar{H}_{k_c i_c} r_{k_c j_c}^{a}
     -P(i_c j_c)\sum_{k_v} \bar{H}_{k_v j_c} r_{i_c k_v}^{a} \nonumber \\
  &\phantom{=}
     +\sum_{d} \bar{H}_{ad} r_{i_c j_c}^{d}
     +P(i_c j_c)\sum_{k_c d} \bar{H}_{k_ca, d i_c} r_{k_c j_c}^{d}
     +P(i_c j_c)\sum_{k_v d} \bar{H}_{k_va, d i_c} r_{k_v j_c}^{d} \nonumber \\
  &\phantom{=}
     +\frac{1}{2}\sum_{k_c l_c} \bar{H}_{k_cl_c, i_cj_c} r_{k_c l_c}^{a}
     +\sum_{k_v l_c} \bar{H}_{k_vl_c, i_cj_c} r_{k_v l_c}^{a}, \label{residual2} \\
  \tilde{r}_{i_v j_c}^{a}
  &= \langle \Phi_{i_v j_c}^{a}|(\bar{H} - E^{\mathrm{IP}})\hat{R}^{\mathrm{CVS}}| \Phi_0\rangle \nonumber \\
  &=-E^{\mathrm{IP}}r_{i_v j_c}^{a}-\sum_{k_c} \bar{H}_{k_c a, j_c i_v}r_{k_c}
    -\sum_{k_c} \bar{H}_{k_c j_c} r_{i_v k_c}^{a}
    -\sum_{k_v} \bar{H}_{k_v i_v} r_{k_v j_c}^{a}
    -\sum_{k_c} \bar{H}_{k_c i_v} r_{k_c j_c}^{a} \nonumber \\
  &\phantom{=}
    +\sum_{d} \bar{H}_{ad} r_{i_v j_c}^{d}
    +\sum_{k_c d} \bar{H}_{k_ca, d i_v} r_{k_c j_c}^{d}
    +\sum_{k_v d} \bar{H}_{k_va, d i_v} r_{k_v j_c}^{d}
    -\sum_{k_c d} \bar{H}_{k_ca, d j_c} r_{k_c i_v}^{d} \nonumber \\
  &\phantom{=}
    +\sum_{k_v l_c} \bar{H}_{k_vl_c, i_vj_c} r_{k_v l_c}^{a}
    +\frac{1}{2}\sum_{k_c l_c} \bar{H}_{k_cl_c, i_vj_c} r_{k_c l_c}^{a}. 
  \label{residual3} 
\end{align} 
The explicit expressions for the one- and two-body components of $\bar{H}$ are
provided in ref~\citenum{Zhang2026}. These components are evaluated using the
standard contraction algorithm, in which the amplitudes of $\hat{R}$ are first
contracted with the UCC cluster amplitudes to construct intermediate
quantities, which are subsequently contracted with the two-electron integrals.
The resulting residual vectors are then used to generate new trial vectors and
iteratively expand the subspace until the targeted eigenvalues and their
corresponding eigenvectors have converged.
The CVS scheme represents an approximation to the ``full-matrix'' treatment in
the corresponding response theories. Nevertheless, this approximation is 
physically well motivated and computationally advantageous. From a physical
perspective, the coupling between core-ionized state and pure-valence ionized
states is generally negligible because of the large spatial separation between
the localized core orbitals and the more diffuse valence orbitals.
In addition, ``full-matrix'' calculations may suffer from spurious
couplings of the targeted core-ionized states with high-lying valence-ionized
and continuum states, leading to considerable numerical difficulties.
One example is the problematic basis-set convergence observed for 1s ionization
energies in full EOMIP-CCSD calculations.\cite{Liu2019} By excluding pure-valence
ionizations configurations, the CVS scheme restores the smooth convergence
of targeted core-level roots. Furthermore, the CVS approximation
substantially reduces the dimension of the similarity-transformed Hamiltonian
matrix in the UCC-EPT eigenvalue equations by eliminating the pure-valence configuration
blocks (see Figure~\ref{fig:cvs}). This reduction significantly improves the
computational efficiency of UCC-EPT calculations for core-ionized states.

\subsection{$\Delta$UCC Approaches for Core-Ionization Energies}
Within the $\Delta$ method, the core-ionization energy is evaluated as the total-energy
difference between the target core-ionized state and the neutral ground state,
$E^{\mathrm{IE}} = E_{\mathrm{ion}}^{N-1} - E_{\mathrm{neutral}}^N$.
Its accuracy therefore depends on a balanced description of both states,
particularly a reliable treatment of the target core-ionized state. A key
feature of the $\Delta$ approach is that orbital relaxation is explicitly
accounted for through separate optimizations of the neutral and ionized states.
For the latter, the substantial reorganization of the remaining electrons following
core-hole creation is first described at the Hartree-Fock (HF) level using a
self-consistent-field (SCF) procedure. Electron correlation, which is absent
at the HF level, is subsequently incorporated by applying post-HF methods to
the separately optimized reference determinants.

The core-ionized SCF calculation is typically initialized by removing an electron
from the targeted core orbital of the neutral-state determinant, thereby generating
a non-Aufbau occupation pattern. However, maintaining this occupation during conventional
SCF optimization is challenging. Even when the core hole is strongly localized,
an electron from a higher-lying occupied orbital may collapse into the core vacancy
during energy-minimizing SCF iterations, leading to a lower-energy configuration rather
than the desired core-ionized state. Therefore, occupation-constrained or state-following strategies
\cite{Bagus1965,Lions1987,Naves1991,Schmitt1992,Triguero1999,Besley2009,Zheng2019,
Hait2020,Kay2020,Zheng2022,Corzo2022,Zamani2023,Zhu2026}
are often employed to maintain the desired occupation and guide the optimization
toward the targeted core-ionized solution. In this work, the core-ionized HF
reference states are obtained using the maximum overlap method (MOM).\cite{Gilbert2008,Liu2014}
At each SCF iteration, candidate molecular orbitals are selected for occupation
according to their projections onto the occupied orbital space from the preceding
iteration, starting from the prescribed core-hole configuration.
Upon convergence, the MOM-SCF procedure yields a core-ionized HF reference state
with the desired non-Aufbau occupation and self-consistently relaxed orbitals.
For molecules containing symmetry-equivalent atoms, symmetry-broken HF
solutions are used to localize the core hole on the selected atom, and the
energies of these localized core-hole states are used in the subsequent
calculations.\cite{Zheng2019,Besley2009}

Once the core-ionized HF reference determinant has been obtained, M{\o}ller--Plesset
perturbation theory, coupled-cluster (CC), or unitary coupled-cluster (UCC) methods
can be applied to incorporate electron correlation and improve the ionized-state
energy. In the core-ionized reference determinant, the vacant core orbital ($a_c$)
belongs to the virtual orbital space. Consequently, double-excitation amplitudes 
involving this orbital, such as $t_{i\phantom{j}j}^{a_c b_v}$ (eq~\ref{amp}), where $i$
and $j$ denote occupied orbitals and $b_v$ denotes a valence virtual orbital,
may be associated with a nearly vanishing orbital-energy denominator,
$|\varepsilon_j+\varepsilon_i-\varepsilon_{a_c}-\varepsilon_{b_v}|$, leading to
numerical instabilities in the amplitude equations. To avoid these instabilities,
the vacant core orbital $a_c$ is excluded from the correlated virtual space.
This frozen-core-vacancy strategy, previously employed in $\Delta$CC calculations,
\cite{Zheng2019,Zheng2022} is adopted here for the $\Delta$UCC3 and $\Delta$qUCCSD
methods. By excluding excitations into the core vacancy, this approximation improves
the numerical stability of the corresponding correlation calculations.

\section{Computational Details}
\label{Sec3}
\subsection{Computational Efficiency of CVS-UCC-EPT Implementation}
The two practical UCC-EPT methods, IP-UCC3 and IP-qUCCSD, have previously
been implemented in the PySCF software package using a generalized-orbital
formalism.\cite{Sun2020_pyscf,Zhang2026} The CVS scheme is incorporated
into these methods to obtain CVS-IP-UCC3 and CVS-IP-qUCCSD, respectively.
In principle, CVS can be implemented by projecting out pure-valence ionization
configurations from the UCC-EPT eigenvalue problem while retaining the original
full-dimensional trial and residual vectors. In the present work, however,
we adopt a more efficient implementation by explicitly incorporating the CVS
ionization operator $\hat{R}^{\mathrm{CVS}}$, defined in eq~\ref{CVS_R_op},
into the UCC-EPT eigenvalue equations. This direct implementation reduces the
dimensions of the trial and residual vectors, thereby lowering both memory
requirements and computational cost relative to the full-dimensional projection
strategy.

In standard IP-UCC3 and IP-qUCCSD calculations, each trial or residual vector
has a dimension of $N_o + \frac{1}{2}N_o(N_o-1)N_u$, identical to that
of the corresponding EOMIP-CCSD vector. Here, $N_o$ and $N_u$ denote the
numbers of correlated occupied and virtual (unoccupied) orbitals, respectively.
Thus, the trial vector dimension scales as $\mathcal{O}(N^3)$ with system size.
When multiple ionized states are targeted, additional trial vectors must be retained
to construct and expand the iterative subspace, increasing the memory requirements.
The computation of additional roots also requires further matrix -- vector products and 
subspace diagonalizations. Consequently, a CVS implementation that employs
full-dimensional vectors may still incur substantial memory and computational costs.
In contrast, the present implementation explicitly restrict the trial and residual
vectors to the CVS configuration space, as reflected in eqs~\ref{residual1}--\ref{residual3},
The resulting vector dimension is
$N_{o_c} + \frac{1}{2}N_{o_c}(N_{o_c}-1)N_u + N_{o_c}N_{o_v}N_u$,
where $N_{o_c}$ and $N_{o_v}$ denote the numbers of core occupied orbitals included
in the targeted ionization manifold and the remaining valence occupied orbitals,
respectively. Given $N_o = N_{o_c} + N_{o_v}$ and the typical condition $N_{o_c} \ll N_o$,
the ratio of the CVS vector dimension to the full-space vector dimension is approximately
$2N_{o_c}/N_o$ of the storage needed for a standard IP-UCC3 or IP-qUCCSD vector.

The most computationally demanding contribution to each matrix--vector product
in standard IP-UCC3 and IP-qUCCSD calculations is the ``ring''-like term
$P(ij)\sum_{kd}\bar{H}_{ka,di}r_{kj}^{d}$. Its evaluation requires
$N_o^2(N_o-1)N_u^2$ floating-point operation (FLOP), giving a formal scaling of
$\mathcal{O}(N^5)$ for each matrix--vector product.
In CVS-IP-UCC3 and CVS-IP-qUCCSD, the cost of the corresponding contractions is
reduced by restricting the ionization manifold to configurations containing at
least one core hole. For the residual component $\tilde{r}_{i_v j_c}^{a}$, the
relevant terms are $\sum_{k_c d} \bar{H}_{k_ca, d i_v} r_{k_c j_c}^{d}$,
$\sum_{k_v d} \bar{H}_{k_va, d i_v} r_{k_v j_c}^{d}$,
and $\sum_{k_c d} \bar{H}_{k_ca, d j_c} r_{k_c i_v}^{d}$, with a combined FLOP
count of $2N_{o_c}^2N_{o_v}N_u^2+N_{o_c}N_{o_v}^2N_u^2$.
For $\tilde{r}_{i_c j_c}^{a}$, the corresponding terms are
$P(i_c j_c)\sum_{k_c d} \bar{H}_{k_ca, d i_c} r_{k_c j_c}^{d}$ and
$P(i_c j_c)\sum_{k_v d} \bar{H}_{k_va, d i_c} r_{k_v j_c}^{d}$, requiring
$N_{o_c}^2(N_{o_c}-1)N_u^2$ and $N_{o_c}(N_{o_c}-1)N_{o_v}N_u^2$ FLOPs, respectively.
For $N_{o_v} \gg N_{o_c}$, the leading CVS contribution scales as
$N_{o_c}N_{o_v}^2N_u^2$, compared with $N_o^3N_u^2$ for the full-space counterpart.
The FLOP count of the dominant ``ring''-like contractions is therefore reduced to 
approximately $N_{o_c}/N_o$ of the full-space value.
Together with the reduction in vector dimension, this yield approximate reduction
factors of $2N_{o_c}/N_o$ for vector storage and $N_{o_c}/N_o$ for the dominant 
matrix--vector contractions. These savings become more significant as system
size increases, provided that the number of targeted core orbitals remains
small relative to the total number of occupied orbitals. All CVS-UCC-EPT
calculations reported in this work employ this reduced-dimensional implementation.

\subsection{Benchmark Calculations}
Benchmark calculations were performed for a set of 16 closed-shell molecules:\cite{Liu2019}
$\ce{CO}$, $\ce{N2}$, $\ce{HF}$, $\ce{F2}$, $\ce{HCN}$, $\ce{CO2}$,
$\ce{N2O}$, $\ce{H2O}$, $\ce{NH3}$, $\ce{C2H2}$, $\ce{CH2O}$, $\ce{C2H4}$,
$\ce{CH4}$, $\ce{CH3CN}$, $\ce{CH3NC}$, and $\ce{CH3OH}$. 
The accuracy of the CVS-UCC-EPT and $\Delta$UCC methods was assessed through
benchmark calculations of the 1s core-ionization energies of these molecules.
Scalar-relativistic effects were included using the spin-free exact
two-component Hamiltonian in its one-electron variant (SFX2C-1e).\cite{Dyall2001,Liu2009}
The correlation-consistent core--valence triple-zeta (cc-pCVTZ) basis sets
recontracted for SFX2C-1e were employed throughout. These basis sets also
facilitate comparison with established benchmark results.
Details of the SFX2C-1e recontracted basis set are available at www.cfour.de.
The molecular geometries were adopted from previous benchmark studies.\cite{Liu2019,Zheng2019}
For $\Delta$UCC calculations involving molecules with symmetry-equivalent atoms,
including \ce{F2}, \ce{N2}, \ce{CO2}, \ce{C2H2}, and \ce{C2H4}, symmetry-broken
Hartree-Fock (HF) solutions were used as reference for the core-ionized states.
In symmetry-adapted HF solutions, core molecular orbitals associated with equivalent
atoms are generally delocalized. Removing an electron from such an orbital
produces delocalized core hole, which does not describe the state-specific orbital
relaxation associated with a localized core vacancy. As a result,  $\Delta$HF
calculations based on delocalized core holes can substantially overestimate
core-ionization energies, in some cases by more than 10 eV.\cite{Besley2009,Zheng2019}
To obtain localized core-hole references, the initial density matrix was constructed
by superposing atomic density matrices while excluding the contribution from
the core orbital of the selected atom, thereby guiding the SCF procedure toward
the desired symmetry-broken solution.\cite{Zheng2019}

The CVS-IP-UCC3 and CVS-IP-qUCCSD results were benchmarked with those obtained
using CVS-EOMIP-CCSD,\cite{Liu2018} CVS-IP-ADC(3),\cite{de_Moura2022c} and CVS-EOMIP-CCSDT.
All calculations employed the same SFX2C-1e Hamiltonian, basis sets, and
molecular geometries to ensure consistent comparisons. CVS-EOMIP-CCSDT
ionization energies were adopted as the reference values for assessing the
CVS-based methods.\cite{Liu2018} CVS-EOMIP-CCSD provides a conventional
non-Hermitian EOM-CC counterpart, whereas CVS-IP-ADC(3) serves as a Hermitian
propagator-based comparison method. Together, these methods enable an
assessment of the performance of CVS-UCC-EPT relative to established approaches
based on different but closely related theoretical frameworks. For
$\Delta$-based benchmarks, results from $\Delta$MP2, $\Delta$MP3, $\Delta$CCSD,
and $\Delta$CCSD(T) were included alongside $\Delta$UCC3 and $\Delta$qUCCSD
under consistent computational conditions. The $\Delta$CCSD(T) ionization
energies served as reference values for evaluating the remaining $\Delta$
methods.\cite{Zheng2019} Previous benchmarks have shown that $\Delta$CCSD(T)
achieves accuracy comparable to that of CVS-EOMIP-CCSDT for core IEs,\cite{Zheng2019,Zheng2022}
supporting a meaningful comparison of the statistical results obtained with the
CVS and $\Delta$ approaches. All UCC-based calculations, as well as the
$\Delta$MP2 and $\Delta$MP3 calculations, were performed using the PySCF
software package.\cite{Sun2020_pyscf}

\section{Results and Discussions}
\label{Sec4}
\subsection{Accuracy of CVS-IP-UCC3 and CVS-IP-qUCCSD}
Table~\ref{table1} presents 27 1s (K-edge) ionization energies (IEs) for
first-row elements in 16 closed-shell molecules, calculated using CVS-IP-ADC(3),
CVS-IP-UCC3, CVS-IP-qUCCSD, and CVS-EOMIP-CCSD, together with statistical
analyses of their deviations from the CVS-EOMIP-CCSDT reference values.
All four methods systematically overestimate the core IEs across the test set.
Among the three Hermitian methods, CVS-IP-qUCCSD yields the smallest mean
absolute deviation (MAD) and standard deviation (SD) of 3.38 eV and 1.15 eV,
respectively. The corresponding values for CVS-IP-UCC3 are approximately 9\%
and 10\% larger, while those for CVS-IP-ADC(3) are larger by 12\% and 52\%,
respectively, establishing CVS-IP-qUCCSD as the most accurate of the three methods
overall. Although CVS-IP-qUCCSD and CVS-IP-UCC3 share the same underlying UCC-EPT
framework, they differ in their truncation schemes for the similarity-transformed
Hamiltonian $\bar{H}$. The former retains all contributions through the double
commutator in both the ground-state amplitude equations and the electron-detachment
eigenvalue equations, whereas the latter employs a third-order perturbative truncation.
The additional higher-order contributions retained in CVS-IP-qUCCSD, as well as
the iterative determination of the ground-state amplitudes, may account for its
improved accuracy and narrower distribution of deviations relative to CVS-IP-UCC3
and the strict perturbation-based CVS-IP-ADC(3). However, this improvement is
less pronounced for core ionization than for valence ionization. In our previous
study of valence ionization,\cite{Zhang2026} the MADs of IP-UCC3 and IP-ADC(3) were
42\% and 63\% larger than that of IP-qUCCSD, respectively, with corresponding 
increases in SDs of 38\% and 123\%. The more modest improvements observed here
suggest that accurate predictions of absolute IEs remain challenging for core-level
states.

Comparison with the non-Hermitian CVS-EOMIP-CCSD method reveals a clear accuracy gap.
The MAD and SD of CVS-IP-qUCCSD are approximately 2 and 3 times those of
CVS-EOMIP-CCSD, respectively, and its deviations span a broader range (1.62 -- 5.11 eV)
than those of CVS-EOMIP-CCSD (1.07 -- 2.30 eV). This difference may be attributed,
in part, to two features of the present UCC-EPT formulation. First, unlike the
naturally terminating Baker-Campbell-Hausdorff (BCH) expansion of $\bar{H}$ in
conventional CC/EOM-CC theory, the corresponding UCC expansion is nonterminating
and must be truncated in practical implementation. Consequently, CVS-IP-UCC3 and
CVS-IP-qUCCSD retain only subsets of the full UCC contributions in their ground-state
amplitude equations and electron-detachment eigenvalue equations. Second,
three-body contributions present in the CVS-EOMIP-CCSD eigenvalue equations
are omitted from the corresponding UCC-EPT formulations.\cite{Zhang2026}
Although this omission reduces the computational cost, it may also limit the
description of electron correlation in core-ionized states. These approximations
appear to have a greater impact on core ionization than on valence ionization,
consistent with the more demanding treatment of orbital relaxation and electron
correlation following core-hole creation. Nevertheless, all four approximate
methods exhibit minimum absolute deviations exceeding 1 eV across the present
test set, indicating their limited accuracy for quantitative predictions of
absolute core IEs. Previous studies have shown that the substantial orbital
relaxation associated with core ionization cannot be adequately described
within an ionization manifold truncated at the 1h+2h1p level.
Higher-rank excitations, such as 3h2p and even 4h3p configurations, are
therefore needed to achieve high accuracy for absolute core IEs.\cite{Liu2019}

We further examine the chemical shifts of the core IEs, for which errors
associated with orbital relaxation and electron correlation may partially
cancel in relative energy differences. Core-level chemical shifts are
sensitive to the local chemical environment of the ionized atom and provide
valuable information on chemical states, charge distribution, bonding,
and electronic structure. The 1s chemical shifts of C, N, O, and F listed
in Table~\ref{table2} are calculated relative to the corresponding 1s IEs
of \ce{CO}, \ce{N2}, \ce{CO}, and \ce{HF}, respectively.
Compared with the absolute core IEs, both CVS-IP-UCC3 and CVS-IP-qUCCSD exhibit
markedly smaller deviations for chemical shifts, indicating substantial error
cancellation. These two CVS-UCC-EPT methods show nearly identical overall
performance: the MAD and SD of CVS-IP-UCC3 are only about 3\% larger than those
of CVS-IP-qUCCSD, and both methods yield an MD of 0.55 eV. This suggests that
the additional higher-order contributions retained in CVS-IP-qUCCSD have a
limited effect on chemical shifts, possibly because their effects largely
cancel between the target and reference ionization energies.

The advantage of CVS-UCC-EPT over CVS-IP-ADC(3), however, remains evident.
Compared with CVS-IP-qUCCSD, CVS-IP-ADC(3) has an MAD approximately
43\% larger (by 0.25 eV), while its SD of 0.75 eV is more than twice as large.
Nevertheless, the three Hermitian methods exhibit similar MDs, indicating
comparable systematic positive biases. The improved performance of the CVS-UCC-EPT 
methods therefore arises primarily from their narrower distributions of deviations.
Consistent with this observation, the deviations range from -1.54 to 1.42 eV
for CVS-IP-ADC(3), compared with -0.49 to 1.07 eV and -0.27 to 1.03 eV for CVS-IP-UCC3
and CVS-IP-qUCCSD, respectively. CVS-EOMIP-CCSD remains more accurate,
with MAD and SD values of 0.26 and 0.22 eV, respectively, compared with 0.58
and 0.34 eV for CVS-IP-qUCCSD. Nevertheless, the relative difference
in these statistical measures are smaller than those observed for the absolute
core IEs, consistent with more effective error cancellation in chemical shifts.

\subsection{Performance of the $\Delta$UCC Methods for Core Ionization Energies}
The preceding assessment shows that UCC-EPT and the other CVS-response-theory-based
methods examined here, with their ionization manifolds restricted to the ``1h+2h1p''
level, yield sizable errors in absolute core IEs largely due to an inadequate
description of orbital relaxation induced by core-hole creation.
Within the response-theory framework, higher-rank excitations are therefore needed
to recover the missing relaxation effects.\cite{Liu2019,Matthews2020,Simons2022} 
By contrast, $\Delta$ approaches explicitly account for orbital relaxation
through separate optimizations of the neutral and core-ionized states, with
electron correlation subsequently incorporated
using a post-HF method when applicable. To assess the performance of UCC within
this state-specific strategy, we benchmark $\Delta$UCC3 and $\Delta$qUCCSD with
several established $\Delta$ methods. Tables~\ref{table3} and \ref{table4}
present the corresponding 1s IEs and chemical shifts calculated using
$\Delta$HF, $\Delta$MP2, $\Delta$MP3, $\Delta$UCC3, $\Delta$qUCCSD, and
$\Delta$CCSD, with the corresponding $\Delta$CCSD(T) results\cite{Zheng2019}
serving as reference values. Here, $\Delta$HF provides a baseline that accounts
for orbital relaxation but excludes electron correlation, whereas $\Delta$MP2
and $\Delta$MP3 introduce electron correlation through successive orders of M\o ller
-- Plesset perturbation theory. In particular, $\Delta$MP3 serves as a
useful third-order perturbative counterpart to CVS-IP-ADC(3), although the two
methods are formulated within different theoretical frameworks. Likewise,
$\Delta$CCSD, $\Delta$UCC3, and $\Delta$qUCCSD are the state-specific
counterpart to CVS-EOMIP-CCSD, CVS-IP-UCC3, and CVS-IP-qUCCSD, respectively.
These comparisons enable an assessment of the CVS and $\Delta$ strategies using
closely related electron-correlation models.

The results in Table~\ref{table3} demonstrate the importance of state-specific
orbital relaxation in calculating absolute core IEs. Even at the HF level,
$\Delta$HF yields an MAD of 0.99 eV and an SD of 0.66 eV, with the MAD already
smaller than those of all four CVS-response-theory-based methods examined in
Section~4.1. This improvement indicates that separate SCF optimizations capture
a large fraction of the orbital relaxation, substantially reducing the errors
before post-HF correlation is introduced. The subsequent inclusion of electron
correlation further improves the accuracy of the calculated core IEs. For
$\Delta$qUCCSD, the magnitude of the electron-correlation correction to the IE,
defined relative to $\Delta$HF, ranges from 0.32 eV for \ce{C^*O}
to 2.10 eV for \ce{F^*2}, highlighting its pronounced system dependence. Relative
to $\Delta$HF, $\Delta$qUCCSD reduces the MAD and SD by approximately 93\% and
83\%, respectively. A systematic improvement is also observed from $\Delta$MP2
to $\Delta$MP3, with the MAD and SD decreasing by 22\% and 29\%, respectively.
Nevertheless, $\Delta$qUCCSD achieves higher accuracy than $\Delta$MP3, with
further reductions of approximately 78\% and 68\% in the MAD and SD, respectively.

Turning to the two $\Delta$UCC methods, $\Delta$UCC3 exhibits relatively large
deviations in absolute core IEs, with an MAD of 0.55 eV and an SD of 0.57 eV,
both exceeding those of $\Delta$MP2 and $\Delta$MP3. Its MD of -0.52 eV further
indicates a systematic tendency to underestimate the reference core IEs. In
contrast, $\Delta$qUCCSD substantially improves the accuracy, reducing the MAD
and SD to 0.07 eV and 0.11 eV, respectively, and achieving accuracy comparable
to that of $\Delta$CCSD. This improvement suggests that a balanced truncation
of the UCC expansion in both the amplitude equations and the energy expression
is crucial for accurate calculations of core IEs.
Specifically, qUCCSD retains up to double commutators in its amplitude equations
and triple commutators in its energy expression, whereas UCC3 employs a third-order
perturbative truncation of the amplitude equations and retains only up to
double commutators in the energy expressions.\cite{Liu2021}
The qUCCSD formulation thus incorporate additional higher-order contributions
through both the determination of cluster amplitudes and the evaluation of
correlation energies. Despite the nonterminating expansion of the UCC
similarity-transformed Hamiltonian, the high accuracy achieved by qUCCSD
supports the effectiveness of a systematic commutator-based truncation
strategy. Further improvements in $\Delta$UCC may be achieved by retaining
additional higher-order commutator contributions beyond the present qUCCSD approximation.

The chemical-shift results in Table~\ref{table4} reveal a different error pattern
from that observed for the CVS-response methods in Section~4.1. Whereas error
cancellation substantially improves the chemical shifts calculated using
CVS-response methods, no comparable systematic improvement is observed for the
correlated $\Delta$ methods. A clear reduction in error occurs only for
$\Delta$HF, whose MAD and SD decrease by 0.51 eV and 0.07 eV, respectively,
relative to those for absolute core IEs. For the correlated $\Delta$ methods,
the MAD and SD generally remain nearly unchanged or increase. This behavior
is particularly evident for $\Delta$UCC3, whose MAD and SD increase from 0.55
and 0.57 eV for absolute core IEs to 0.75 eV and 0.67 eV for chemical shifts,
respectively. In contrast, $\Delta$qUCCSD maintains high accuracy for chemical
shifts, with an MAD of 0.08 eV and SD of 0.10 eV. The lack of systematic 
improvement among the correlated $\Delta$ methods reflects the fact that errors
in the target and reference IEs may either cancel or reinforce each other,
making chemical shifts a stringent test of a method's consistency across
different core-ionized states. Overall, $\Delta$qUCCSD achieves accuracy
comparable to that of $\Delta$CCSD for both absolute core IEs and chemical shifts.

The strongly relaxed core-hole reference states can complicate the iterative solution
of nonlinear CC and UCC amplitude equations, increasing the risk of convergence
difficulties. The convergence behavior therefore provides an important measure
of the numerical robustness of these correlation models for core-ionized states.
In the present calculations, $\Delta$UCC3 fails to converge for all three
distinct 1s-ionized states of \ce{NNO}, whereas $\Delta$qUCCSD fails for the
core-ionized states associated with the central N atom of \ce{NNO} and the C
atom of \ce{CH2O}. In contrast, all corresponding $\Delta$CCSD calculations
converge. This contrasting convergence behavior suggests that the numerical
difficulties may be associated with the specific UCC approximations.
In particular, the convergence failures of $\Delta$UCC3 may be related to its
third-order perturbative truncation. Although iterative amplitude optimization
can introduce terms beyond third order, these higher-order contributions are
not systematically balanced by all other terms of the same perturbative order.
Such an imbalance may compromise both numerical convergence and accuracy,
particularly for strongly relaxed core-ionized states. Consistent with this
interpretation, previous benchmarks have shown that UCC3 and IP-UCC3 perform
similarly to, or in some cases worse than, the corresponding third-order ADC(3)
and IP-ADC(3) methods.\cite{Liu2022,Yu2025,Zhang2026}
The commutator-truncated scheme adopted in qUCCSD appears to offer a more favorable
balance between accuracy and numerical stability, as reflected in its smaller
deviations and fewer convergence failures, although the latter are not
entirely eliminated. Systematically retaining additional higher-order
commutator contributions may further improve the accuracy and numerical
robustness of UCC-based methods for core-ionized states.

\section{Conclusions and Outlooks}
\label{Sec5}
In this work, we have implemented the core-valence separation (CVS) scheme
within the unitary coupled-cluster (UCC)-based electron-propagator theory (EPT)
framework and developed two practical methods, CVS-IP-UCC3 and CVS-IP-qUCCSD,
for calculating 1s ionization energies (IEs) and their chemical shifts.
Their performance has been systematically assessed with established CVS-based
response methods, including CVS-IP-ADC(3) and CVS-EOMIP-CCSD. The corresponding
state-specific $\Delta$UCC3 and $\Delta$qUCCSD methods have also been examined
alongside conventional $\Delta$MP2, $\Delta$MP3, and $\Delta$CCSD approaches,
enabling a comparison of the CVS and $\Delta$ strategies at closely related
levels of electron correlation. Among the CVS-based response methods,
CVS-IP-qUCCSD outperforms CVS-IP-UCC3 and CVS-IP-ADC(3) but remains less
accurate than CVS-EOMIP-CCSD for both absolute core IEs and chemical shifts.
The sizable errors in absolute core IEs reflect the limitations of the ``1h+2h1p''
ionization manifold in describing core-hole-induced orbital relaxation.
By contrast, state-specific orbital optimization in the $\Delta$ approaches
substantially improves the accuracy of absolute core IEs, with $\Delta$qUCCSD
achieving accuracy comparable to that of $\Delta$CCSD and outperforming $\Delta$UCC3,
$\Delta$MP2 and $\Delta$MP3. Unlike the CVS-based response methods, however,
the correlated $\Delta$ approaches show no systematic improvement in chemical-shift
accuracy relative to absolute core IEs. The superior performance of qUCCSD over
UCC3 in both formulations underscores the importance of an appropriate
truncation of the UCC expansion, while convergence failures in some $\Delta$UCC
calculations reveal remaining challenges in numerical robustness. Future
developments will focus on extending the CVS-UCC-EPT formulations to higher-level
ionization manifolds and developing more systematic commutator truncation
schemes, such as eqUCCSD and cUCCSD,\cite{Liu2022} to improve the treatment of
orbital relaxation and electron correlation as well as numerical robustness.
These developments may further enhance the reliability of UCC-based methods for
core-ionized states while preserving the Hermitian eigenvalue structure of the UCC-EPT.

\clearpage
\begin{ThreePartTable}
  \begin{TableNotes}
   \item[a] Relativistic effects are treated using the SFX2C-1e scheme with the
    cc-pCVTZ basis set recontracted for the SFX2C-1e calculations.
    In the table header, the method names are abbreviated as ADC(3), UCC3,
    qUCCSD, CCSD, and CCSDT, respectively. The atom undergoing 1s ionization is
    shown in bold and marked with an asterisk.
    Deviations from the corresponding CVS-EOMIP-CCSDT core IEs reported
    in ref~\citenum{Liu2019} are given in parentheses.
    ``MD'', ``MAD'', ``SD'', ``MaxD'', and ``MinD'' denote the mean
    deviation, mean absolute deviation, standard deviation, maximum deviation,
    and minimum deviation (the most negative signed deviation), respectively.
   \item[b] Ref~\citenum{de_Moura2022c}.
  \end{TableNotes}
  {\setlength{\tabcolsep}{11pt}
  \begin{longtable}{cccccc}
    \caption{1s ionization energies (eV) computed using the CVS-IP-ADC(3),
     CVS-IP-UCC3, CVS-IP-qUCCSD, CVS-EOMIP-CCSD, and CVS-EOMIP-CCSDT methods.\tnote{a}}
     \label{table1} \\
    \toprule
    \multicolumn{1}{c}{Molecule}     &\multicolumn{1}{c}{ADC(3)\tnote{b}} &
    \multicolumn{1}{c}{UCC3}         &\multicolumn{1}{c}{qUCCSD} &
    \multicolumn{1}{c}{CCSD}         &\multicolumn{1}{c}{CCSDT}  \\

    \midrule
    \endfirsthead

    \multicolumn{2}{c}{\tablename\ \thetable{} -- {\sl (continued)}} \\
    \toprule
    \multicolumn{1}{c}{Molecule} &\multicolumn{1}{c}{ADC(3)} &
    \multicolumn{1}{c}{UCC3}     &\multicolumn{1}{c}{qUCCSD} &
    \multicolumn{1}{c}{CCSD}     &\multicolumn{1}{c}{CCSDT}  \\
    \midrule
    \endhead

    \bottomrule
    \multicolumn{6}{r}{{\sl (continued)}} \\
    \endfoot
    \insertTableNotes
    \endlastfoot

    \ce{\mathbf{C}^*2H4}  &293.55(2.70)  &293.71(2.86)  &293.50(2.65)  &292.26(1.41)  &290.85   \\
    \ce{\mathbf{C}^*H4}   &293.20(2.34)  &293.50(2.64)  &293.36(2.50)  &292.07(1.21)  &290.86   \\
    \ce{\mathbf{C}^*2H2}  &294.05(2.69)  &294.08(2.72)  &293.90(2.54)  &292.62(1.26)  &291.36   \\
    \ce{CH3N\mathbf{C}^*} &294.69(2.34)  &295.11(2.76)  &294.80(2.45)  &294.07(1.72)  &292.35   \\
    \ce{\mathbf{C}^*H3OH} &294.78(2.31)  &295.04(2.57)  &294.88(2.41)  &293.76(1.29)  &292.47   \\
    \ce{\mathbf{C}^*H3CN} &295.19(2.38)  &295.49(2.68)  &295.33(2.52)  &294.13(1.32)  &292.81   \\
    \ce{CH3\mathbf{C}^*N} &295.14(2.24)  &295.28(2.38)  &295.12(2.22)  &294.06(1.16)  &292.90   \\
    \ce{\mathbf{C}^*H3NC} &296.12(2.71)  &296.12(2.71)  &295.91(2.50)  &294.78(1.37)  &293.41   \\
    \ce{H\mathbf{C}^*N}   &295.66(2.07)  &295.78(2.19)  &295.63(2.04)  &294.66(1.07)  &293.59   \\
    \ce{\mathbf{C}^*H2O}  &296.56(1.94)  &296.92(2.30)  &296.71(2.09)  &295.94(1.32)  &294.62   \\
    \ce{\mathbf{C}^*O}    &297.80(1.33)  &298.36(1.89)  &298.09(1.62)  &297.64(1.17)  &296.47   \\
    \ce{\mathbf{C}^*O2}   &299.48(1.45)  &300.20(2.17)  &299.97(1.94)  &299.52(1.49)  &298.03   \\
    \ce{\mathbf{N}^*H3}   &409.18(3.63)  &409.34(3.79)  &409.15(3.60)  &407.04(1.49)  &405.55   \\
    \ce{CH3C\mathbf{N}^*} &410.22(4.51)  &409.93(4.22)  &409.59(3.88)  &407.53(1.81)  &405.71   \\
    \ce{HC\mathbf{N}^*}   &411.10(4.22)  &410.85(3.97)  &410.55(3.67)  &408.45(1.57)  &406.88   \\
    \ce{CH3\mathbf{N}^*C} &411.61(4.59)  &410.90(3.88)  &410.59(3.57)  &408.38(1.36)  &407.02   \\
    \ce{\mathbf{N}^*NO}   &412.57(3.65)  &412.94(4.02)  &412.48(3.56)  &410.76(1.84)  &408.92   \\
    \ce{\mathbf{N}^*2}    &413.20(3.17)  &413.18(3.15)  &412.95(2.92)  &411.25(1.22)  &410.03   \\
    \ce{N\mathbf{N}^*O}   &416.11(2.96)  &416.62(3.47)  &416.50(3.35)  &414.90(1.75)  &413.15   \\
    \ce{CH3\mathbf{O}^*H} &544.62(5.62)  &544.15(5.15)  &543.84(4.84)  &541.05(2.05)  &539.00   \\
    \ce{CH2\mathbf{O}^*}  &545.83(6.39)  &545.06(5.62)  &544.55(5.11)  &541.68(2.24)  &539.44   \\
    \ce{H2\mathbf{O}^*}   &544.74(4.95)  &544.52(4.73)  &544.29(4.50)  &541.53(1.74)  &539.79   \\
    \ce{C\mathbf{O}^*2}   &547.73(6.33)  &546.93(5.53)  &546.40(5.00)  &543.70(2.30)  &541.40   \\
    \ce{NN\mathbf{O}^*}   &548.86(7.23)  &547.45(5.82)  &546.59(4.96)  &543.92(2.29)  &541.63   \\
    \ce{C\mathbf{O}^*}    &549.06(6.49)  &547.79(5.22)  &547.34(4.77)  &544.57(2.00)  &542.57   \\
    \ce{H\mathbf{F}^*}    &699.99(5.77)  &699.44(5.22)  &699.19(4.97)  &696.09(1.87)  &694.22   \\
    \ce{\mathbf{F}^*2}    &702.59(5.87)  &702.20(5.48)  &701.70(4.98)  &699.00(2.28)  &696.72   \\
    \midrule
    MD                    &3.77    &3.67    &3.38    &1.61    &  \\
    MAD                   &3.77    &3.67    &3.38    &1.61    &  \\
    SD                    &1.75    &1.27    &1.15    &0.39    &  \\
    MaxD                  &7.23    &5.82    &5.11    &2.30    &  \\
    MinD                  &1.33    &1.89    &1.62    &1.07    &  \\
    \bottomrule
  \end{longtable}}
\end{ThreePartTable}

\clearpage
\begin{ThreePartTable}
  \begin{TableNotes}
   \item[a]
    Relativistic effects are treated using the SFX2C-1e scheme with the
    cc-pCVTZ basis set recontracted for the SFX2C-1e calculations.
    The method names in the table header are abbreviated as ADC(3), UCC3,
    qUCCSD, CCSD, and CCSDT, respectively.
    Deviations from the corresponding CVS-EOMIP-CCSDT chemical shifts reported
    in ref~\citenum{Liu2019} are given in parentheses. ``MD'', ``MAD'', ``SD'',
    ``MaxD'', and ``MinD'' denote the mean deviation, the mean absolute deviation,
    the standard deviation, the maximum positive deviation, and the minimum deviation
    (the most negative singed deviation), respectively.
   \item[b] Ref~\citenum{de_Moura2022c}.
  \end{TableNotes}
  {\setlength{\tabcolsep}{12pt}
  \begin{longtable}{cccccc}
    \caption{Chemical shifts (in eV) of the 1s ionization energies (IEs) computed
      using CVS-IP-ADC(3), CVS-IP-UCC3, CVS-IP-qUCCSD, CVS-EOMIP-CCSD, and
      CVS-EOMIP-CCSDT methods, with the corresponding C and O 1s IEs of
      \ce{CO}, the N 1s IEs of \ce{N2}, and F 1s IEs of \ce{HF} used as reference
      values.\tnote{a}} \label{table2} \\
    \toprule
    \multicolumn{1}{c}{Molecule}     &\multicolumn{1}{c}{ADC(3)\tnote{b}} &
    \multicolumn{1}{c}{UCC3}         &\multicolumn{1}{c}{qUCCSD}      &
    \multicolumn{1}{c}{CCSD}         &\multicolumn{1}{c}{CCSDT}      \\

    \midrule
    \endfirsthead

    \multicolumn{2}{c}{\tablename\ \thetable{} -- {\sl (continued)}} \\
    \toprule
    \multicolumn{1}{c}{Molecule}     &\multicolumn{1}{c}{ADC(3)}   &\multicolumn{1}{c}{UCC3}
    &\multicolumn{1}{c}{qUCCSD}      &\multicolumn{1}{c}{CCSD}     &\multicolumn{1}{c}{CCSDT}  \\
    \midrule
    \endhead

    \bottomrule
    \multicolumn{6}{r}{{\sl (continued)}} \\
    \endfoot
    \insertTableNotes
    \endlastfoot

    \ce{\mathbf{C}^*O}    &297.80      &298.36      &298.09       &297.64         &296.47  \\
    \ce{\mathbf{C}^*2H4}  &-4.24(1.38) &-4.66(0.96) &-4.59(1.03)  &-5.38(0.24)    &-5.62   \\
    \ce{\mathbf{C}^*H4}   &-4.60(1.01) &-4.86(0.75) &-4.73(0.88)  &-5.57(0.04)    &-5.61   \\
    \ce{\mathbf{C}^*2H2}  &-3.75(1.36) &-4.28(0.83) &-4.19(0.92)  &-5.02(0.09)    &-5.11   \\
    \ce{CH3N\mathbf{C}^*} &-3.11(1.01) &-3.26(0.86) &-3.29(0.83)  &-3.57(0.55)    &-4.12   \\
    \ce{\mathbf{C}^*H3OH} &-3.02(0.98) &-3.32(0.68) &-3.21(0.79)  &-3.88(0.12)    &-4.00   \\
    \ce{\mathbf{C}^*H3CN} &-2.60(1.06) &-2.87(0.79) &-2.76(0.90)  &-3.51(0.15)    &-3.66   \\
    \ce{CH3\mathbf{C}^*N} &-2.66(0.91) &-3.08(0.49) &-2.97(0.60)  &-3.58(-0.01)   &-3.57   \\
    \ce{\mathbf{C}^*H3NC} &-1.68(1.38) &-2.24(0.82) &-2.18(0.88)  &-2.86(0.20)    &-3.06   \\
    \ce{H\mathbf{C}^*N}   &-2.14(0.74) &-2.58(0.30) &-2.46(0.42)  &-2.98(-0.10)   &-2.88   \\
    \ce{\mathbf{C}^*H2O}  &-1.24(0.61) &-1.44(0.41) &-1.39(0.46)  &-1.70(0.15)    &-1.85   \\
    \ce{\mathbf{C}^*O2}   & 1.68(0.12) & 1.84(0.28) & 1.88(0.32)  &1.88 (0.32)    & 1.56   \\
    \hline                                                                                
    \ce{\mathbf{N}^*2}    &413.20      &413.18      &412.95       &411.25         &410.03  \\
    \ce{\mathbf{N}^*H3}   &-4.03(0.45) &-3.84(0.64) &-3.80(0.68)  &-4.21(0.27)    &-4.48   \\
    \ce{CH3C\mathbf{N}^*} &-2.99(1.33) &-3.25(1.07) &-3.36(0.96)  &-3.73(0.59)    &-4.32   \\
    \ce{HC\mathbf{N}^*}   &-2.10(1.05) &-2.33(0.82) &-2.40(0.75)  &-2.80(0.35)    &-3.15   \\
    \ce{CH3\mathbf{N}^*C} &-1.59(1.42) &-2.28(0.73) &-2.36(0.65)  &-2.87(0.14)    &-3.01   \\
    \ce{\mathbf{N}^*NO}   &-0.63(0.48) &-0.24(0.87) &-0.47(0.64)  &-0.49(0.62)    &-1.11   \\
    \ce{N\mathbf{N}^*O}   & 2.90(-0.22)& 3.44(0.32) & 3.55(0.43)  & 3.65(0.53)    & 3.12   \\
    \hline                                                                                
    \ce{C\mathbf{O}^*}    &549.06       &547.79       &547.34       &544.57       &542.57  \\
    \ce{CH3\mathbf{O}^*H} &-4.45(-0.88) &-3.64(-0.07) &-3.50(0.07)  &-3.52(0.05)  &-3.57   \\
    \ce{CH2\mathbf{O}^*}  &-3.23(-0.10) &-2.73(0.40)  &-2.80(0.33)  &-2.89(0.24)  &-3.13   \\
    \ce{H2\mathbf{O}^*}   &-4.32(-1.54) &-3.27(-0.49) &-3.05(-0.27) &-3.04(-0.26) &-2.78   \\
    \ce{C\mathbf{O}^*2}   &-1.33(-0.16) &-0.86(0.31)  &-0.94(0.23)  &-0.87(0.30)  &-1.17   \\
    \ce{NN\mathbf{O}^*}   &-0.20(0.74)  &-0.34(0.60)  &-0.75(0.19)  &-0.65(0.29)  &-0.94   \\
    \hline                                                                                
    \ce{H\mathbf{F}^*}    &699.99       &699.44       &699.19       &696.09       &694.22  \\
    \ce{\mathbf{F}^*2}    &2.60(0.10)   &2.76(0.26)   &2.51(0.01)   &2.91(0.41)   &2.50    \\
    \hline
    MD                    &0.57    &0.55    &0.55    &0.23      &    \\
    MAD                   &0.83    &0.60    &0.58    &0.26      &    \\
    SD                    &0.75    &0.35    &0.34    &0.22      &    \\
    MaxD                  &1.42    &1.07    &1.03    &0.62      &    \\
    MinD                  &-1.54   &-0.49   &-0.27   &-0.26     &    \\
    \bottomrule
  \end{longtable}}
\end{ThreePartTable}

\clearpage
{\footnotesize
\begin{ThreePartTable}
  \begin{TableNotes}
   \item[a] Relativistic effects are treated using the SFX2C-1e scheme with the
     cc-pCVTZ basis set recontracted for the SFX2C-1e calculations.
     Deviations from the corresponding $\Delta$CCSD(T) core IEs reported
     in ref~\citenum{Zheng2019} are given in parentheses.
     The atom undergoing 1s ionization is shown in bold and marked with an
     asterisk. The computed values are ``MD'', ``MAD'', ``SD'', ``MaxD'',
     and ``MinD'' denote the mean deviation, the mean absolute deviation,
     the standard deviation, the maximum positive deviation, and the minimum
     deviation ( the most negative signed deviation), respectively.
   \item[b] NC indicates that the UCC calculations for the core-ionized states
     failed to converge. These cases are excluded form the statistical analysis.
  \end{TableNotes}
  \begin{longtable}{cccccccc}
    \caption{1s core ionization energies (eV) computed using the $\Delta$HF,
      $\Delta$MP2, $\Delta$MP3, $\Delta$UCC3, $\Delta$qUCCSD,  $\Delta$CCSD 
      and $\Delta$CCSD(T) methods\tnote{a}}
    \label{table3} \\
    \toprule
    \multicolumn{1}{c}{Molecule}        &\multicolumn{1}{c}{$\Delta$HF}     &
    \multicolumn{1}{c}{$\Delta$MP2}     &\multicolumn{1}{c}{$\Delta$MP3}    &
    \multicolumn{1}{c}{$\Delta$UCC3}    &\multicolumn{1}{c}{$\Delta$qUCCSD} &
    \multicolumn{1}{c}{$\Delta$CCSD}    &\multicolumn{1}{c}{$\Delta$CCSD(T)}  \\
    \midrule
    \endfirsthead

    \multicolumn{2}{c}{\tablename\ \thetable{} -- {\sl (continued)}} \\
    \toprule
    \multicolumn{1}{c}{Molecule}       &\multicolumn{1}{c}{$\Delta$HF}     &
    \multicolumn{1}{c}{$\Delta$MP2}    &\multicolumn{1}{c}{$\Delta$MP3}    &
    \multicolumn{1}{c}{$\Delta$UCC3}   &\multicolumn{1}{c}{$\Delta$qUCCSD} &
    \multicolumn{1}{c}{$\Delta$CCSD}   &\multicolumn{1}{c}{$\Delta$CCSD(T)} \\
    \midrule
    \endhead

    \multicolumn{8}{r}{{\sl (continued)}} \\
    \endfoot
    \insertTableNotes
    \endlastfoot
      \ce{\mathbf{C}^*2H4}  &290.36(-0.89) &291.34( 0.09) &291.40( 0.15) &290.76(-0.50) &291.23(-0.02) &291.22(-0.03) &291.25  \\
      \ce{\mathbf{C}^*H4}   &290.69(-0.56) &291.12(-0.13) &291.27( 0.02) &291.25( 0.00) &291.25( 0.00) &291.25( 0.00) &291.25  \\
      \ce{\mathbf{C}^*2H2}  &290.81(-0.95) &292.37( 0.60) &292.27( 0.50) &290.81(-0.95) &291.74(-0.02) &291.74(-0.02) &291.76  \\
      \ce{CH3N\mathbf{C}^*} &292.19(-0.64) &293.98( 1.15) &293.73( 0.90) &291.28(-1.55) &292.85( 0.03) &292.86( 0.04) &292.83  \\
      \ce{\mathbf{C}^*H3OH} &292.34(-0.49) &292.80(-0.03) &292.88( 0.05) &292.84( 0.01) &292.85( 0.02) &292.85( 0.02) &292.83  \\
      \ce{\mathbf{C}^*H3CN} &292.75(-0.39) &293.19( 0.05) &293.30( 0.16) &292.23(-0.91) &293.17( 0.04) &293.17( 0.03) &293.14  \\
      \ce{CH3\mathbf{C}^*N} &292.31(-0.91) &294.32( 1.11) &293.97( 0.75) &291.73(-1.49) &293.22( 0.01) &293.22( 0.00) &293.21  \\
      \ce{\mathbf{C}^*H3NC} &293.27(-0.51) &293.80( 0.02) &293.83( 0.05) &293.78( 0.00) &293.80( 0.02) &293.80( 0.02) &293.78  \\
      \ce{H\mathbf{C}^*N}   &292.98(-0.91) &294.98( 1.10) &294.63( 0.75) &292.57(-1.31) &293.88( 0.00) &293.88( 0.00) &293.88  \\
      \ce{\mathbf{C}^*H2O}  &293.96(-0.93) &295.80( 0.91) &295.49( 0.60) &294.11(-0.78) &NC\tnote{b}   &294.91( 0.02) &294.89  \\
      \ce{\mathbf{C}^*O}    &296.47(-0.22) &297.76( 1.07) &297.58( 0.89) &295.05(-1.64) &296.79( 0.10) &296.76( 0.07) &296.69  \\
      \ce{\mathbf{C}^*O2}   &299.17( 1.10) &297.59(-0.47) &298.76( 0.70) &298.43( 0.36) &298.48( 0.42) &298.46( 0.40) &298.06  \\
      \ce{\mathbf{N}^*H3}   &405.29(-0.82) &405.97(-0.15) &406.11( 0.00) &406.07(-0.04) &406.08(-0.03) &406.08(-0.03) &406.11  \\
      \ce{CH3C\mathbf{N}^*} &405.10(-1.07) &406.37( 0.20) &406.35( 0.18) &405.70(-0.47) &406.15(-0.02) &406.13(-0.04) &406.17  \\
      \ce{HC\mathbf{N}^*}   &406.26(-1.10) &407.75( 0.39) &407.67( 0.31) &406.62(-0.75) &407.34(-0.03) &407.32(-0.05) &407.37  \\
      \ce{CH3\mathbf{N}^*C} &405.98(-1.27) &407.36( 0.12) &407.28( 0.03) &407.11(-0.14) &407.17(-0.08) &407.16(-0.08) &407.24  \\
      \ce{\mathbf{N}^*NO}   &408.72(-0.59) &410.19( 0.87) &409.89( 0.58) &NC            &409.42( 0.10) &409.38( 0.07) &409.31  \\
      \ce{\mathbf{N}^*2}    &409.61(-0.85) &411.27( 0.81) &411.03( 0.56) &409.30(-1.17) &410.50( 0.03) &410.46(-0.01) &410.47  \\
      \ce{N\mathbf{N}^*O}   &413.89( 0.68) &412.93(-0.28) &414.03( 0.82) &NC            &NC            &413.58( 0.37) &413.21  \\
      \ce{CH3\mathbf{O}^*H} &538.36(-1.36) &539.66(-0.05) &539.65(-0.06) &539.61(-0.10) &539.63(-0.08) &539.63(-0.08) &539.71  \\
      \ce{CH2\mathbf{O}^*}  &538.36(-1.73) &540.08( 0.00) &539.97(-0.12) &539.91(-0.18) &539.95(-0.13) &539.95(-0.13) &540.09  \\
      \ce{H2\mathbf{O}^*}   &539.31(-1.18) &540.39(-0.09) &540.45(-0.04) &540.43(-0.06) &540.44(-0.04) &540.44(-0.08) &540.49  \\
      \ce{C\mathbf{O}^*2}   &540.88(-1.03) &541.87(-0.04) &541.93( 0.01) &541.83(-0.08) &541.87(-0.05) &541.86(-0.05) &541.91  \\
      \ce{NN\mathbf{O}^*}   &540.69(-1.45) &542.87( 0.72) &542.25( 0.10) &NC            &541.98(-0.16) &541.98(-0.17) &542.14  \\
      \ce{C\mathbf{O}^*}    &541.71(-1.53) &543.40( 0.16) &543.19(-0.05) &543.10(-0.13) &543.12(-0.12) &543.12(-0.12) &543.24  \\
      \ce{H\mathbf{F}^*}    &693.53(-1.46) &694.97(-0.03) &694.92(-0.07) &694.93(-0.07) &694.94(-0.06) &694.94(-0.06) &695.00  \\
      \ce{\mathbf{F}^*2}    &695.19(-2.19) &697.79( 0.41) &697.45( 0.07) &696.80(-0.58) &697.29(-0.09) &697.28(-0.10) &697.38  \\

      \midrule
      MD                    &-0.86  & 0.31  & 0.29  &-0.52  &-0.01  & 0.00  &  \\
      MAD                   & 0.99  & 0.41  & 0.32  & 0.55  & 0.07  & 0.08  &  \\
      SD                    & 0.66  & 0.48  & 0.34  & 0.57  & 0.11  & 0.12  &  \\
      MaxD                  & 1.10  & 1.15  & 0.90  & 0.36  & 0.42  & 0.40  &  \\
      MinD                  &-2.19  &-0.47  &-0.12  &-1.64  &-0.16  &-0.17  &  \\
    \bottomrule
  \end{longtable}
\end{ThreePartTable}
}

\clearpage
{\footnotesize
\begin{ThreePartTable}
  \begin{TableNotes}
   \item[a]
    Relativistic effects are treated using the SFX2C-1e scheme with the
    cc-pCVTZ basis set recontracted for the SFX2C-1e calculations.
    Deviations from the corresponding $\Delta$CCSD(T) chemical shifts reported
    in ref~\citenum{Zheng2019} are given in parentheses.
    ``MD'', ``MAD'', ``SD'', ``MaxD'', and ``MinD'' denote the mean
    deviation, the mean absolute deviation, the standard deviation, the maximum
    positive deviation, and the minimum deviation (the most negative signed deviation),
    respectively.
   \item[b] NC indicates that the UCC calculations for the core-ionized states
     failed to converge. These cases are excluded form the statistical analysis.
  \end{TableNotes}
  \begin{longtable}{cccccccc}
    \caption{Chemical shifts (in eV) of the 1s ionization energies (IEs) computed
      using $\Delta$HF, $\Delta$MP2, $\Delta$MP3, $\Delta$UCC3, $\Delta$qUCCSD, 
      $\Delta$CCSD, and $\Delta$CCSD(T) methods, with the corresponding C and O
      1s IEs of \ce{CO}, the N 1s IEs of \ce{N2}, and F 1s IEs of \ce{HF} used as
      reference values.\tnote{a}} \label{table4} \\
    \toprule
     \multicolumn{1}{c}{Molecule}         &\multicolumn{1}{c}{$\Delta$HF}
    &\multicolumn{1}{c}{$\Delta$MP2}      &\multicolumn{1}{c}{$\Delta$MP3}
    &\multicolumn{1}{c}{$\Delta$UCC3}     &\multicolumn{1}{c}{$\Delta$qUCCSD}
    &\multicolumn{1}{c}{$\Delta$CCSD}     &\multicolumn{1}{c}{$\Delta$CCSD(T)} \\

    \midrule
    \endfirsthead

    \multicolumn{2}{c}{\tablename\ \thetable{} -- {\sl (continued)}} \\
    \toprule
     \multicolumn{1}{c}{Molecule}         &\multicolumn{1}{c}{$\Delta$HF}
    &\multicolumn{1}{c}{$\Delta$MP2}      &\multicolumn{1}{c}{$\Delta$MP3}
    &\multicolumn{1}{c}{$\Delta$UCC3}     &\multicolumn{1}{c}{$\Delta$qUCCSD}
    &\multicolumn{1}{c}{$\Delta$CCSD}     &\multicolumn{1}{c}{$\Delta$CCSD(T)} \\
    \midrule
    \endhead

    \bottomrule
    \multicolumn{8}{r}{{\sl (continued)}} \\
    \endfoot
    \insertTableNotes
    \endlastfoot

    \ce{\mathbf{C}^*O}    &296.47       &297.76       &297.58       &295.05       &296.79       &296.76       &296.69 \\
    \ce{\mathbf{C}^*2H4}  &-6.11(-0.67) &-6.41(-0.98) &-6.17(-0.74) &-4.30(1.14)  &-5.56(-0.13) &-5.54(-0.10) &-5.44  \\
    \ce{\mathbf{C}^*H4}   &-5.78(-0.34) &-6.64(-1.20) &-6.31(-0.87) &-3.81(1.63)  &-5.54(-0.10) &-5.51(-0.07) &-5.44  \\
    \ce{\mathbf{C}^*2H2}  &-5.66(-0.73) &-5.39(-0.46) &-5.31(-0.38) &-4.24(0.69)  &-5.05(-0.12) &-5.02(-0.09) &-4.93  \\
    \ce{CH3N\mathbf{C}^*} &-4.29(-0.42) &-3.78( 0.08) &-3.85( 0.01) &-3.77(0.09)  &-3.94(-0.07) &-3.90(-0.03) &-3.86  \\
    \ce{\mathbf{C}^*H3OH} &-4.14(-0.27) &-4.96(-1.10) &-4.70(-0.84) &-2.22(1.65)  &-3.94(-0.08) &-3.91(-0.05) &-3.86  \\
    \ce{\mathbf{C}^*H3CN} &-3.73(-0.17) &-4.57(-1.01) &-4.28(-0.73) &-2.82(0.73)  &-3.62(-0.07) &-3.60(-0.04) &-3.55  \\
    \ce{CH3\mathbf{C}^*N} &-4.17(-0.69) &-3.44( 0.04) &-3.61(-0.13) &-3.33(0.15)  &-3.57(-0.10) &-3.54(-0.07) &-3.48  \\
    \ce{\mathbf{C}^*H3NC} &-3.20(-0.30) &-3.96(-1.05) &-3.75(-0.84) &-1.27(1.64)  &-2.99(-0.08) &-2.96(-0.05) &-2.91  \\
    \ce{H\mathbf{C}^*N}   &-3.50(-0.69) &-2.77( 0.03) &-2.94(-0.14) &-2.48(0.33)  &-2.91(-0.10) &-2.88(-0.07) &-2.81  \\
    \ce{\mathbf{C}^*H2O}  &-2.52(-0.72) &-1.96(-0.16) &-2.09(-0.29) &-0.94(0.86)  &NC\tnote{b}  &-1.85(-0.05) &-1.80  \\
    \ce{\mathbf{C}^*O2}   & 2.69( 1.32) &-0.17(-1.54) & 1.18(-0.19) & 3.37(2.00)  & 1.69( 0.32) & 1.70( 0.33) & 1.37  \\
    \hline                                                                                                            
    \ce{\mathbf{N}^*2}    &409.61       &411.27       &411.03       &409.30       &410.50       &410.46       &410.47 \\
    \ce{\mathbf{N}^*H3}   &-4.33( 0.03) &-5.31(-0.95) &-4.92(-0.57) &-3.22(1.13)  &-4.41(-0.06) &-4.37(-0.02) &-4.35  \\
    \ce{CH3C\mathbf{N}^*} &-4.51(-0.21) &-4.90(-0.61) &-4.68(-0.39) &-3.59(0.70)  &-4.35(-0.05) &-4.33(-0.03) &-4.30  \\
    \ce{HC\mathbf{N}^*}   &-3.35(-0.25) &-3.52(-0.42) &-3.38(-0.26) &-2.68(0.42)  &-3.16(-0.06) &-3.14(-0.04) &-3.10  \\
    \ce{CH3\mathbf{N}^*C} &-3.64(-0.41) &-3.91(-0.69) &-3.75(-0.53) &-2.19(1.03)  &-3.33(-0.11) &-3.30(-0.08) &-3.22  \\
    \ce{\mathbf{N}^*NO}   &-0.89( 0.26) &-1.09( 0.06) &-1.14( 0.02) &NC           &-1.08( 0.07) &-1.07( 0.08) &-1.15  \\
    \ce{N\mathbf{N}^*O}   & 4.28( 1.53) & 1.65(-1.09) & 3.00( 0.26) &NC           &NC           & 3.12( 0.37) & 2.74  \\
    \hline                                                                                                            
    \ce{C\mathbf{O}^*}    &541.71       &543.40       &543.19       &543.10       &543.12       &543.12       &543.24 \\
    \ce{CH3\mathbf{O}^*H} &-3.35( 0.17) &-3.74(-0.21) &-3.53(-0.01) &-3.49( 0.03) &-3.49( 0.04) &-3.49( 0.03) &-3.53  \\
    \ce{CH2\mathbf{O}^*}  &-3.35(-0.20) &-3.32(-0.16) &-3.22(-0.06) &-3.19(-0.04) &-3.17(-0.01) &-3.17(-0.02) &-3.15  \\
    \ce{H2\mathbf{O}^*}   &-2.40( 0.36) &-3.00(-0.25) &-2.73( 0.02) &-2.67( 0.08) &-2.68( 0.07) &-2.68( 0.07) &-2.75  \\
    \ce{C\mathbf{O}^*2}   &-0.82( 0.50) &-1.53(-0.20) &-1.26( 0.07) &-1.27( 0.05) &-1.25( 0.07) &-1.26( 0.07) &-1.32  \\
    \ce{NN\mathbf{O}^*}   &-1.02( 0.08) &-0.53( 0.56) &-0.94( 0.16) &NC           &-1.14(-0.04) &-1.15(-0.05) &-1.09  \\
    \hline                                                                                                            
    \ce{H\mathbf{F}^*}    &693.53       &694.97       &694.92       &694.93       &694.94       &694.94       &695.00 \\
    \ce{\mathbf{F}^*2}    &1.66(-0.72)  &2.82(0.44)   &2.52(0.14)   &1.87(-0.52)  &2.35(-0.03)  &2.34(-0.05)  &2.38   \\
    \hline
    MD                    &-0.11  &-0.47   &-0.27   & 0.69  &-0.03  & 0.00   &   \\
    MAD                   & 0.48  & 0.58   & 0.33   & 0.75  & 0.08  & 0.08   &   \\
    SD                    & 0.59  & 0.55   & 0.35   & 0.67  & 0.10  & 0.12   &   \\
    MaxD                  & 1.53  & 0.56   & 0.26   & 2.00  & 0.32  & 0.37   &   \\
    MinD                  &-0.73  &-1.54   &-0.87   &-0.52  &-0.13  &-0.10   &   \\
    \bottomrule
  \end{longtable}
\end{ThreePartTable}
}

\clearpage

\section*{Note}
The authors declare no competing financial interest.

\begin{acknowledgement}
This work has been supported by the National Natural Science Foundation of China
(Grant No.~22173005). J. L.\ thanks Prof.~Lan Cheng at Johns Hopkins University
for helpful discussions and useful suggestions for implementation.
J. L.\ also thanks Dr.~Xuechen Zheng at Suzhou National Laboratory for
assistance in confirming the $\Delta$HF and $\Delta$CC reference values.
\end{acknowledgement}

\clearpage
\bibliography{cvs-ip-uccept}

\end{document}